\documentclass[aps,twocolumn,superscriptaddress,prl,amsmath,amssymb,10pt,aps,longbibliography]{revtex4-2}

\usepackage[colorlinks=true]{hyperref}
\usepackage{lipsum}
\usepackage{graphicx}
\usepackage{latexsym}
\usepackage{amsmath}
\usepackage{amsthm}
\usepackage{amssymb}
\usepackage{epstopdf} 
\usepackage{enumitem}
\usepackage{setspace}
\usepackage{dcolumn}
\usepackage{bm}
\usepackage{setspace} 
\usepackage{slashed}
\usepackage{color}
\usepackage{youngtab}
\usepackage{tikz}
\usepackage{tikz-3dplot}
\usepackage{braket}
\usepackage{makeidx}
\usepackage{cancel}
\usepackage{subfigure}
\usepackage{pbox}
\usepackage{kotex}
\usepackage[normalem]{ulem}

\usepackage{lipsum}
\graphicspath{{Figures/}}

\usetikzlibrary{shapes,snakes,arrows,chains,matrix,positioning,scopes,calc}
\usetikzlibrary{decorations.markings}

\usepackage{moreverb}
\allowdisplaybreaks 

\begin{document}
	
	\title{Fast Exact Local-Quench Dynamics via Toeplitz Principal Minors}

	\author{Minsu Park}
	\affiliation{Department of Physics, Korea Advanced Institute of Science and Technology (KAIST), Daejeon 34141, Korea}

	\author{Eun-Gook Moon}
	\thanks{egmoon@kaist.ac.kr}
	\affiliation{Department of Physics, Korea Advanced Institute of Science and Technology (KAIST), Daejeon 34141, Korea}

	\date{\today}

	\begin{abstract}
		We uncover a hidden principal-minor structure in the exact determinant representation of Gaus
		sian local-quench dynamics: the entire real-time response is encoded in the leading principal minors of a single block-Toeplitz matrix. Conventional direct-determinant approaches fail to exploit this structure and instead evaluate an independent determinant at each time step, resulting in a total cost of \(O((Jt_{\max})N_s^3)\), where \(N_s\) is the single-particle Hilbert-space dimension, \(J\) is a characteristic energy scale, and \(t_{\max}\) is the maximum evolution time. We overcome this computational bottleneck by applying a time-domain block Levinson recursion to this nested structure, generating the entire time trace in a single sweep after a one-time diagonalization of the single-particle Hamiltonian and yielding an effective fixed-accuracy complexity of \(O(N_s^3+(Jt_{\max})^4)\). We further develop a mode-space formulation of the same recursion directly in the single-particle spectral basis, reducing the observed scaling to \(O(N_s^3+(Jt_{\max})^3)\) with systematically controllable accuracy. Using the Kitaev honeycomb model as a benchmark, our method reproduces direct determinant calculations with high precision and resolves persistent oscillations at exceptionally long evolution times, reaching \(3Jt_{\max}\sim1000\). By organizing the full time trace as a single structured recursion, our approach enables controlled calculations of long-time Gaussian local-quench dynamics without repeated full-space determinant evaluations or uncontrolled dynamical truncations.
	\end{abstract}

	\maketitle

\textit{Introduction.\textbf{---}}
Real-time dynamics following a local perturbation is a fundamental probe of quantum many-body systems. 
The X-ray edge problem is a paradigmatic example: a sudden local potential produces an orthogonality catastrophe and a singular dynamical response~\cite{anderson1967infrared, nozieres1969singularities,schotte1969tomonaga}. 
Closely related local-quench determinant structures appear in quantum impurity dynamics, Loschmidt echoes, full counting statistics, and spin dynamics in Kitaev-type systems ~\cite{knap2012time,silva2008statistics,levitov1993charge,klich2002full,schonhammer2007full,gamayun2020fredholm}. These settings are also experimentally motivated by Ramsey interferometry of impurities in Fermi gases,
electron counting in mesoscopic conductors, and neutron-scattering probes of Kitaev materials
~\cite{cetina2016ultrafast,gustavsson2006counting,banerjee2017neutron}. Despite their diverse physical realizations, these problems share a common computational structure: their real-time responses can be expressed as Gaussian determinants generated by a local quench.

In the conventional direct-determinant calculations, the determinant at each final time is treated as an independent object, requiring repeated matrix construction and determinant evaluation. At fixed temporal resolution, each sampled time requires an \(O(N_s^3)\) determinant evaluation for a single-particle Hilbert-space dimension \(N_s\), resulting in a total cost of \(O((Jt_{\max})N_s^3)\), where \(J\) is the characteristic energy scale and \(t_{\max}\) is the maximum evolution time. This bottleneck becomes increasingly severe as \(N_s\) grows, particularly in higher-dimensional systems. Thus, the availability of an exact determinant formula does not by itself make long-time dynamics computationally accessible: what is missing is a structure that organizes the determinants at successive final times into a single problem.

Here, we uncover the missing mathematical structure. We show that the exact determinants describing Gaussian local-quench dynamics at successive times are not independent but instead form a nested sequence of leading principal minors of a single block-Toeplitz matrix in the time domain. Advancing the final time by one discrete time step corresponds to appending a single block row and column while preserving the preceding matrix as a leading principal submatrix. This hidden relation organizes the full determinant sequence into a single structured problem, providing the basis for an efficient and systematically controllable calculation of long-time dynamics.

A block Levinson recursion~\cite{levinson1946wiener,trench1964algorithm,wiggins1965recursive} naturally exploits this principal-minor structure and generates the complete determinant sequence in a single sweep. After a one-time diagonalization of the single-particle Hamiltonian, the time-domain recursion acts solely within the local time sector, thereby replacing the multiplicative space-time cost of repeated full-space determinants with separate spatial and temporal contributions. We further recast the same recursion in the single-particle spectral representation by encoding the recursive data as energy-dependent generating functions. In the resulting mode-space formulation, each recursive update is evaluated directly from local spectral data resolved into \(n_b\) energy bins, rather than from the growing set of time-domain Toeplitz blocks. Since maintaining fixed accuracy requires only \(n_b\propto Jt_{\max}\), this formulation reduces the observed temporal scaling from \(O((Jt_{\max})^4)\) to \(O((Jt_{\max})^3)\), with accuracy systematically controlled by the energy-bin resolution.

We benchmark both recursions using spin dynamics in the Kitaev model, where a local spin excitation generates an X-ray-edge-type local quench~
\cite{kitaev2006anyons,baskaran2007exact,PhysRevLett.112.207203,
	knolle2015dynamics,udagawa2021theoretical}. Such dynamics is commonly treated using a one-particle approximation, which captures important spectral features but truncates the full quench-induced fermionic response without a generally available control parameter. Our method instead evaluates the full Gaussian determinant without an additional dynamical truncation. It reproduces direct determinant results with high precision at accessible times and resolves persistent oscillations up to \(3Jt_{\max}\sim1000\). 

More generally, the framework applies to Gaussian local quenches with a finite active scattering sector and a time-translation-invariant projected Green function. The microscopic model enters the recursion only through the local scattering kernel and either the projected Green function or its local spectral representation. This separation allows the recursion to be combined with analytical or numerical methods for obtaining these inputs, providing a route to long-time calculations in a broader class of Gaussian local-quench problems.

\medskip
\noindent
\textit{Formalism and main result.\textbf{---}} As a representative quantity, we consider the normalized Gaussian
local-quench determinant~\cite{klich2002full,udagawa2021theoretical}
\begin{equation}
	\begin{aligned}
		\mathcal{L}_{j}(t)
		&=
		\frac{
			\mathrm{Tr}\!\left[
			e^{-(\beta-it)H}e^{-it(H+H_{V_j})}
			\right]
		}{
			\mathrm{Tr}\!\left[e^{-\beta H}\right]
		}
		\\
		&=
		\sqrt{
			\frac{
				\det\!\left[
				I+e^{-(\beta-it)A}e^{-it(A+V_j)}
				\right]
			}{
				\det\!\left[I+e^{-\beta A}\right]
			}
		} .
	\end{aligned}
	\label{eq:full_det}
\end{equation}
Here,
$H=\frac{1}{4}\mathbf{c}^{\mathsf T}A\mathbf{c}$ and
$H_{V_j}=\frac{1}{4}\mathbf{c}^{\mathsf T}V_j\mathbf{c}$
are quadratic Majorana Hamiltonians,
$\mathbf{c}^{\mathsf T}=(c_1,\ldots,c_{N_s})$, and
$A$ and $V_j$ are $N_s\times N_s$ single-particle matrices.
The branch of the square root is fixed continuously from
$\mathcal L_j(0)=1$.

A direct determinant calculation evaluates Eq.~\eqref{eq:full_det}
independently at every sampled final time. At fixed temporal resolution,
sampling a maximum dimensionless time $Jt_{\max}$ requires
$O(Jt_{\max})$ full-space determinant evaluations and hence a total
cost of $O((Jt_{\max})N_s^3)$. Below, we outline the essential steps of the recursive formulation, with detailed derivations provided in the Supplemental Material (SM).

To expose the temporal structure, we Trotterize the two single-particle evolution products in Eq.~\eqref{eq:full_det} on the same complex-time contour. We denote the resulting block-cyclic inverse Green matrices for the unperturbed and locally quenched evolutions by \(G_0^{-1}\) and \(G^{-1}\), respectively. The contour contains \(n\) slices along the complex-time segment associated with \(e^{-(\beta-it)A}\) and \(m\) slices along the real-time segment, governed by \(A\) for \(G_0^{-1}\) and by \(A+V_j\) for \(G^{-1}\). Both matrices therefore have dimension \((n+m)N_s\). In our numerical benchmarks, we take \(n\to\infty\) analytically and discretize only the real-time segment. For clarity, we present the corresponding continuum-limit expressions:
\begin{equation}
	\begin{aligned}
		\det G_0^{-1}
		&=
		\det\!\left[I+e^{-(\beta-it)A}e^{-itA}\right],
		\\
		\det G^{-1}
		&=
		\det\!\left[
		I+e^{-(\beta-it)A}e^{-it(A+V_j)}
		\right].
	\end{aligned}
	\label{eq:contour_determinants}
\end{equation}
The determinant of a block-cyclic contour matrix reduces to that of the
ordered single-particle evolution around the complete contour. For the unperturbed system, the real-time factors cancel only in the complete contour product, yielding \(\det G_0^{-1}=\det[I+e^{-\beta A}]\), whereas the individual components of \(G_0\) retain the relative-time dependence displayed below.

Defining the scattering kernel \(K=G_0^{-1}-G^{-1}\), the normalized determinant amplitude becomes
\begin{equation}
	\mathcal L_j(t)
	=
	\sqrt{\frac{\det G^{-1}}{\det G_0^{-1}}}
	=
	\sqrt{\det(I-KG_0)}.
	\label{eq:contour_det}
\end{equation}
For the Kitaev bond quench, an alternative exact Dyson formulation reconstructs the full time-dependent response from the unperturbed Green function~\cite{PhysRevLett.112.207203}. While both formulations resum the same Gaussian local-quench problem, the finite contour representation used here directly exposes the nested block-Toeplitz structure across successive final times.

Let $P_m$ project onto the local active sector, namely the $p$ local
Majorana modes on which the perturbation acts over the $m$ real-time
slices in $[0,t_m]$, and let $Q_m=I-P_m$. Since the local scattering
kernel has support only in the active sector, $K=P_m K P_m$. In a basis ordered as the complementary $Q_m$ sector followed by the
active $P_m$ sector, the operator takes the block-triangular form
\begin{equation}
	I-KG_0=
	\begin{pmatrix}
		I_{Q_m} & 0\\
		-P_mKG_0Q_m & P_m(I-KG_0)P_m
	\end{pmatrix}.
\end{equation}
The complementary sector contributes only an identity diagonal block,
so that the determinant reduces exactly to
\begin{equation}
	\mathcal L_j(t_m)=\sqrt{\det T_m},
	\qquad
	T_m\equiv P_m(I-KG_0)P_m ,
	\label{eq:projected_det}
\end{equation}
where the determinant is taken within the local active sector.
For a quench acting on a local block of dimension \(p\), \(T_m\) is a
\(pm\times pm\) matrix. The spatial propagation is encoded in the
projected Green function, so only the number \(m\) of real-time slices
grows with the final time. This reduction provides the starting point
for the recursive determinant formulation developed below.

The temporal structure becomes explicit in the single-particle
eigenbasis of $A$. In the continuum limit of the contour
discretization, the free Green function restricted to the local
active sector takes the form
\begin{equation}
	(G_0)_{rr'}^{(i,j)}
	=
	\begin{cases}
		\displaystyle
		\sum_{\lambda}
		U_{r\lambda}U^{*}_{r'\lambda}
		\left(1-\nu_\lambda\right)
		e^{i\epsilon_\lambda(j-i+1)\Delta t},
		& i\leq j,
		\\[10pt]
		\displaystyle
		-\sum_{\lambda}
		U_{r\lambda}U^{*}_{r'\lambda}
		\nu_\lambda
		e^{i\epsilon_\lambda(j-i+1)\Delta t},
		& i>j,
	\end{cases}
	\label{eq:restricted_G0}
\end{equation}
where
\begin{equation}
	\nu_\lambda=\frac{1}{1+e^{-\beta\epsilon_\lambda}},
	\qquad
	\Delta t=\frac{t_m}{m}.
\end{equation}
Here, $U_{r\lambda}$ is the amplitude of the single-particle
eigenmode $\lambda$ on the local site $r$, and $\epsilon_\lambda$ is
its corresponding energy. The corresponding finite-discretization expression is given in the Supplemental Material.
Two consequences follow from Eq.~\eqref{eq:restricted_G0}. First, the
restricted free Green function depends on the real-time indices only
through $j-i$. Since $K$ is diagonal in the real-time index, the
projected matrix has the exact block-Toeplitz form
\begin{equation}
	(T_m)_{ij}=\mathcal{A}_{i-j},
	\qquad i,j=1,\ldots,m,
	\label{eq:toeplitz}
\end{equation}
where each block $\mathcal{A}_{i-j}$ acts only in the $p$-dimensional local
subspace.
Second, fix the time step $\Delta t$ and regard $T_m$ as the matrix
constructed over the maximum interval $[0,t_m]$, with
$t_m=m\Delta t$. Let $P_l$ restrict the local active sector to its first
$l$ real-time slices and define
\begin{equation}
	T_l=P_l(I-KG_0)P_l .
\end{equation}
Because the kernel on the preceding slices is unchanged when the
time interval is extended, $T_l$ is precisely the leading principal
block submatrix of $T_m$. In the continuum limit, its determinant
gives the local-quench amplitude at
\begin{equation}
	t_l=l\Delta t=\frac{l}{m}t_m,
	\qquad
	D_l=\det T_l,
	\qquad
	\mathcal L_j(t_l)=\sqrt{D_l}.
	\label{eq:principal_minors}
\end{equation}
Thus, increasing the final time from $t_l$ to $t_{l+1}$ leaves the
existing $l$ time blocks unchanged and appends only one block row and
one block column. The full real-time trace is therefore encoded in
the nested leading principal minors $T_1,T_2,\ldots,T_m$ of a single block-Toeplitz matrix. This nested block-Toeplitz structure is precisely what the block Levinson recursion exploits~\cite{levinson1946wiener,trench1964algorithm,wiggins1965recursive}. At step \(s\), the \(sp\times sp\) matrix \(T_s\) appears in the \((s+1)p\times(s+1)p\) matrix \(T_{s+1}\) as both its leading and trailing principal block submatrix:
\begin{equation}
	T_{s+1}
	=
	\begin{pmatrix}
		T_s & \mathcal{E}_s^R \\
		(\mathcal{F}_s)^{T,R} & \mathcal A_0
	\end{pmatrix}
	=
	\begin{pmatrix}
		\mathcal A_0 & \mathcal{E}_s^T \\
		\mathcal{F}_s & T_s
	\end{pmatrix},
	\label{eq:bordering}
\end{equation}
where \(\mathcal E_s\) and \(\mathcal F_s\) collect the newly added
boundary blocks, \(R\) reverses their block order, and \(T\) converts
a block column into the corresponding block row. The forward and backward
Levinson vectors are defined by
\begin{align}
	T_s\mathbf f_s=\widehat I_1,
	\qquad
	T_s\mathbf b_s=\widehat I_s,
\end{align}
where \(\widehat I_k\) denotes a block vector with the \(p\times p\)
identity matrix in its \(k\)th position and zero blocks elsewhere.
Embedding these solutions into the enlarged problem gives
\begin{align}
	T_{s+1}
	\begin{pmatrix}
		\mathbf f_s\\
		0
	\end{pmatrix}
	&=
	\widehat I_1+\epsilon_s^f\widehat I_{s+1},
	\\
	T_{s+1}
	\begin{pmatrix}
		0\\
		\mathbf b_s
	\end{pmatrix}
	&=
	\epsilon_s^b\widehat I_1+\widehat I_{s+1},
\end{align}
Thus, each embedded vector already solves the enlarged system at all
interior blocks, leaving a residual only at the newly added boundary.
These residuals define the forward and backward reflection matrices
\(\epsilon_s^f\) and \(\epsilon_s^b\). Appropriate linear combinations
of the two embedded solutions cancel the boundary residuals and yield
the updated vectors \(\mathbf f_{s+1}\) and \(\mathbf b_{s+1}\).

The determinant update follows directly from the Schur complement. Since
the last block of \(\mathbf b_{l+1}\) is the lower-right block of
\(T_{l+1}^{-1}\), the leading principal determinants satisfy
\begin{align}
	D_{l+1}
	=
	\frac{D_l}
	{\det\!\left[(\mathbf b_{l+1})_{l+1}\right]},
	\qquad
	D_1=\det T_1,
	\label{eq:det_update}
\end{align}
where \(D_l=\det T_l\) and
\((\mathbf b_{l+1})_{l+1}\) denotes the last block of the backward
solution. Therefore, a single Levinson sweep over \(T_m\) generates the
complete sequence \(D_1,\ldots,D_m\), and hence the entire real-time
trace, rather than only the determinant at the maximum time. We refer
to this implementation as the time-domain Levinson recursion.

Computationally, each Levinson step \(s\) costs \(O(sp^3)\). Summing over all steps, the complete sweep requires \(O(m^2p^3)\) operations, compared with \(O(m^3p^3)\) for a dense factorization of \(T_m\). The \(N_s\)-dependent work is confined to the one-time diagonalization of the single-particle Hamiltonian and construction of the local spectral data, giving a total cost \(O(N_s^3+m^2p^3)\). For the fixed-accuracy discretization protocol used here, \(m\propto(Jt_{\max})^2\), yielding the effective scaling \(O(N_s^3+(Jt_{\max})^4)\).

Finally, we formulate the same Levinson recursion directly in mode
space. For the forward and backward Levinson vectors $f_s$ and $b_s$
at step $s$, we introduce the energy-dependent generating functions
\begin{equation}
	F_s(\epsilon_\lambda)
	=
	\sum_{k=1}^{s}(\textbf{f}_s)_k z_\lambda^k,
	\qquad
	E_s(\epsilon_\lambda)
	=
	\sum_{k=1}^{s}(\textbf{b}_s)_k z_\lambda^k,
\end{equation}
where $z_\lambda=(1-i\Delta t\,\epsilon_\lambda)^{-1}$.
The time-domain inner products defining the reflection matrices are
then evaluated directly as spectral sums involving
$F_s(\epsilon_\lambda)$ and $E_s(\epsilon_\lambda)$, avoiding explicit
reconstruction of the full set of time-domain Toeplitz blocks.
Moreover, the block Levinson recursion induces closed update relations
for these generating functions and their energy derivatives. This
constitutes an exact mode-space reformulation before any energy
binning is introduced.

For numerical efficiency, we group nearby energies into bins,
Taylor-expand the generating functions about each bin center, and
combine their derivatives with precomputed local spectral moments.
The binning error is systematically controlled by the bin resolution
and expansion order. Rather than explicitly summing over the \(s\)
time-domain blocks at recursion step \(s\), the mode-space algorithm
updates the values and derivatives of \(F_s\) and \(E_s\) at the
\(n_b\) bin centers. For fixed local block size and expansion order,
each recursion step therefore requires \(O(n_b)\) operations,
independent of \(s\). The total temporal cost is consequently reduced
from \(O(m^2)\) to \(O(mn_b)\). Since
\(m\propto(Jt_{\max})^2\) and the required number of bins grows
approximately as \(n_b\propto Jt_{\max}\), this yields the observed
effective scaling reduction from \(O((Jt_{\max})^4)\) to
\(O((Jt_{\max})^3)\). Further details are given in the Supplemental
Material.

\medskip
\noindent
\textit{Benchmark and efficiency.\textbf{---}} We benchmark both the time-domain and mode-space recursions using real-time spin correlations in the Kitaev model with a three-spin interaction. The explicit Hamiltonian and parameter conventions are provided in the Supplemental Material. In this setting, a local spin insertion induces an X-ray-edge-type local quench. We first compare the time-domain recursion with the commonly used one-particle approximation. At longer times, the mode-space formulation extends the calculation beyond the practical reach of the time-domain recursion and resolves persistent oscillations. We further compare the computational scaling of repeated direct determinant evaluations, the time-domain recursion, and the mode-space recursion as functions of system size and maximum evolution time \(t_{\max}\).

\begin{figure}[htb!]
	\includegraphics[width=8.5cm]{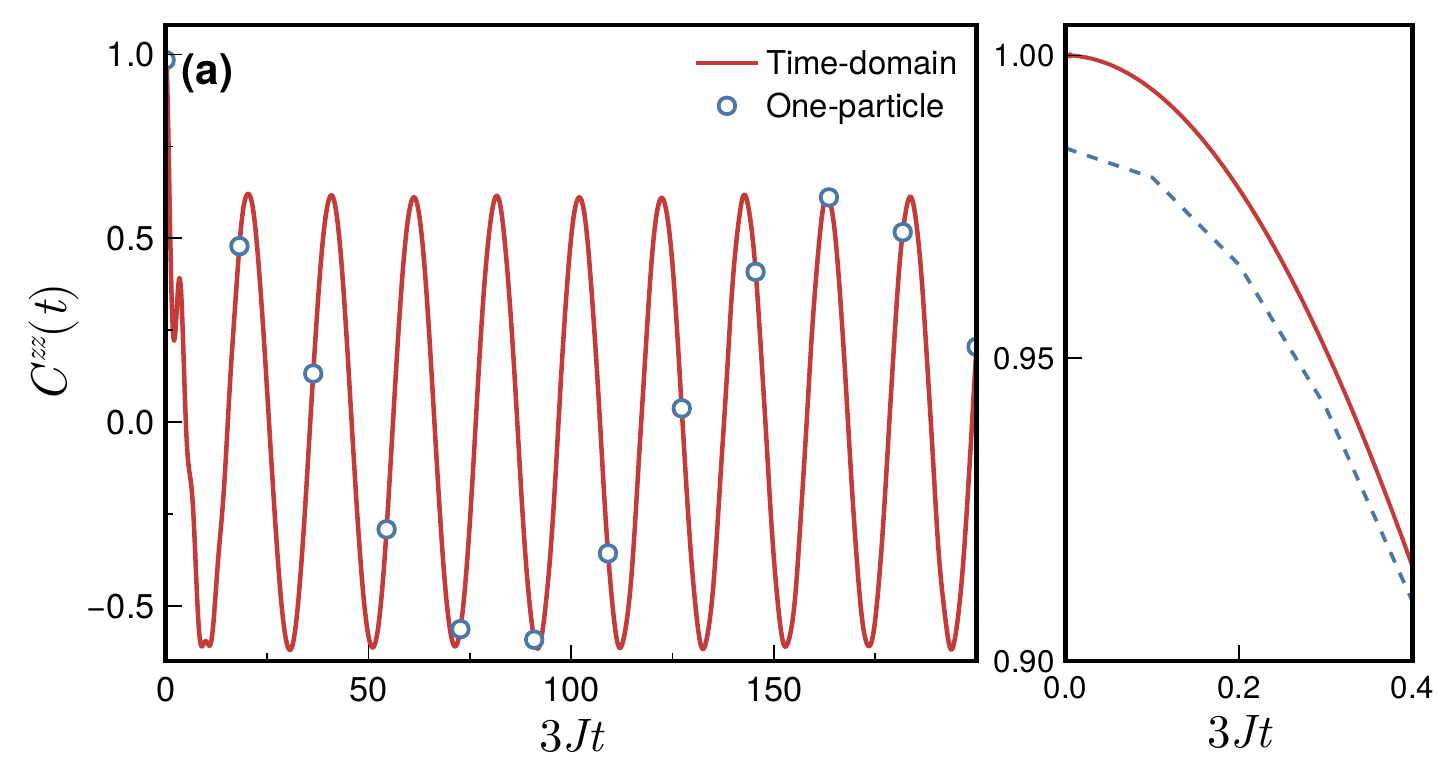}
	\includegraphics[width=8.5cm]{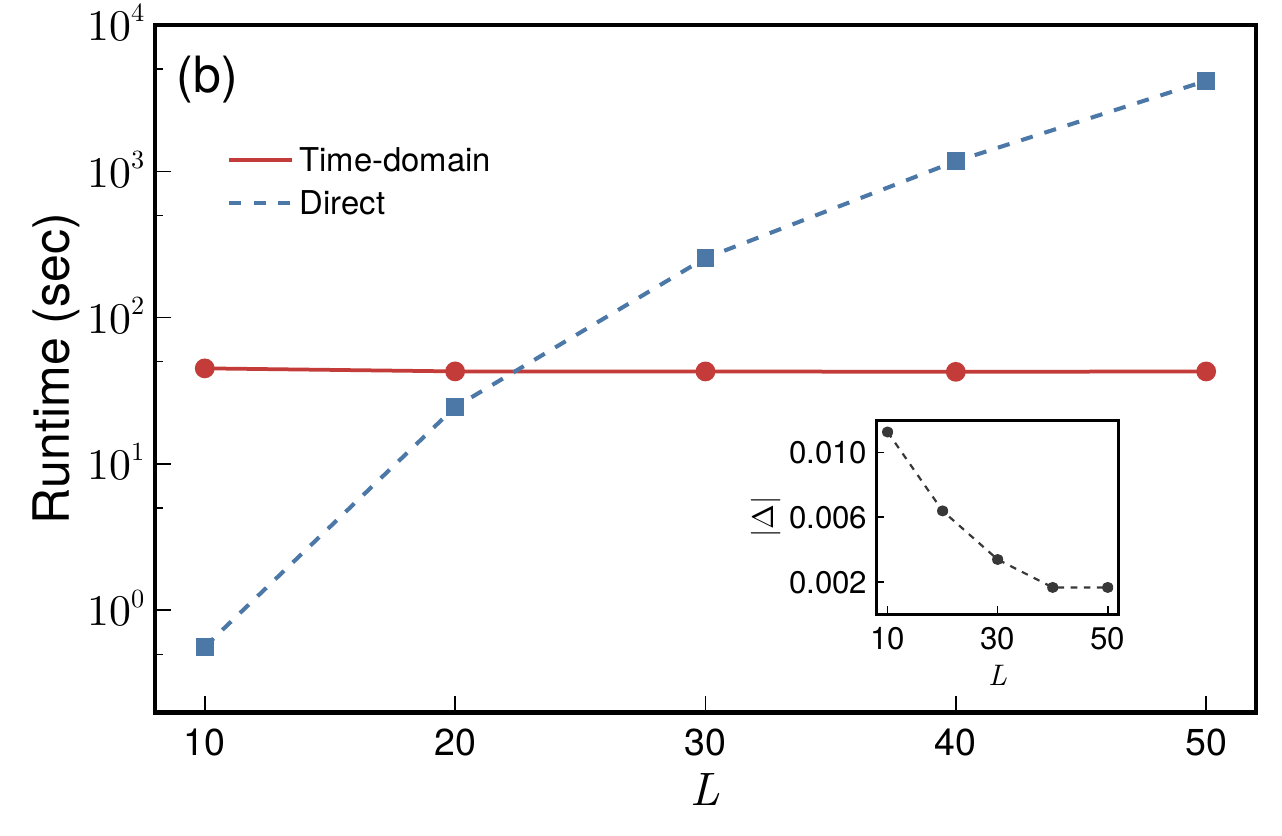}
	\caption{
		(a) \(C^{zz}(t)=\langle \sigma^{z}_{i}(t)\sigma^{z}_{i}(0)\rangle\)
		in the Kitaev model with a three-spin interaction. The solid line denotes the
		time-domain recursion result, while blue markers denote the one-particle
		approximation. The right-hand zoom panel compares the two curves at short times.
		(b) Runtime as a function of the linear system size \(L\) at fixed
		\(3Jt_{\max}=50\), with total Majorana dimension
		\(N_{\mathrm{tot}}=2L^2\). The time-domain recursion is compared with repeated
		direct evaluations of the full-space determinant. The reported runtime for the
		time-domain recursion excludes the one-time construction of the single-particle
		spectrum and local spectral data, isolating the subsequent temporal recursion.
		The inset shows the absolute difference between the direct determinant and
		time-domain recursion results at sampled times.
	}
\end{figure}

A commonly used approach to Kitaev spin dynamics is the one-particle approximation, which captures important spectral features but retains only the one-particle contribution to the full quench-induced fermionic response. Because this truncation lacks a generally available control parameter, its accuracy may depend on the model, parameter regime, and observable. Our time-domain recursion instead evaluates the full Gaussian determinant entering the dynamical correlation function without this additional approximation. As shown in Fig.~1(a), the difference is most clearly visible in the short-time zoom: the determinant result satisfies the exact equal-time normalization at \(t=0\), whereas the one-particle approximation slightly underestimates the equal-time correlator owing to the omitted multiparticle spectral weight~\cite{knolle2015dynamics}. This short-time discrepancy therefore provides a sensitive diagnostic of contributions beyond the one-particle sector.

This benchmark also illustrates the practical advantage of treating the
dynamics as a Toeplitz principal-minor sequence. The time-domain recursion, with its effective \(O((Jt_{\max})^4)\) scaling, obtains the full time trace up to
\(3Jt_{\max}\sim200\) in a stable and controlled manner, beyond the range that
is practical for repeated direct determinant evaluations. The improvement
arises because all time points are treated as a single structured
principal-minor problem rather than as independent determinants. Thus, even
before the mode-space acceleration is introduced, the time-domain recursion
already provides a practical long-time determinant method.

The system-size dependence is summarized in Fig.~1(b). At fixed \(3Jt_{\max}=50\), we compare the time-domain recursion with repeated direct evaluations of the full-space determinant in Eq.~(1) as the linear system size \(L\) is varied. Here, the Majorana single-particle matrix has dimension \(N_s=N_{\mathrm{tot}}=2L^2\). To isolate the temporal recursion, the runtime reported for the recursive approach is measured after the one-time \(N_s\)-dependent construction of the single-particle spectrum and local spectral data. The direct approach grows rapidly with \(L\), reflecting the repeated manipulation of full single-particle matrices. By contrast, the subsequent principal-minor recursion acts only on the active time-domain kernel and therefore exhibits only a weak residual dependence on \(L\). This behavior directly illustrates the separation between the one-time spatial preprocessing cost and the ensuing temporal recursion.

\begin{figure}[htb!]
	\includegraphics[width=8.5cm]{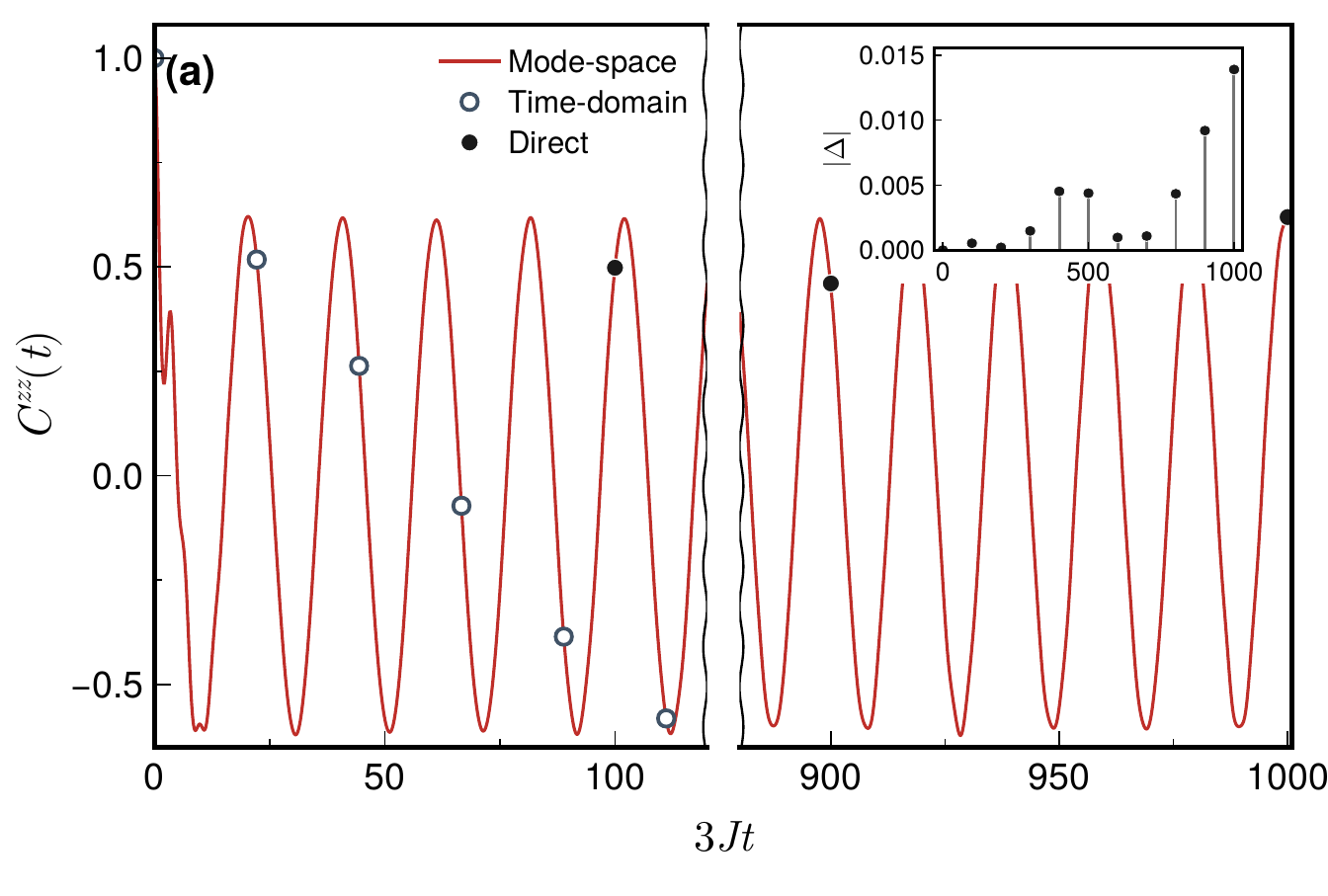}
	\includegraphics[width=8.5cm]{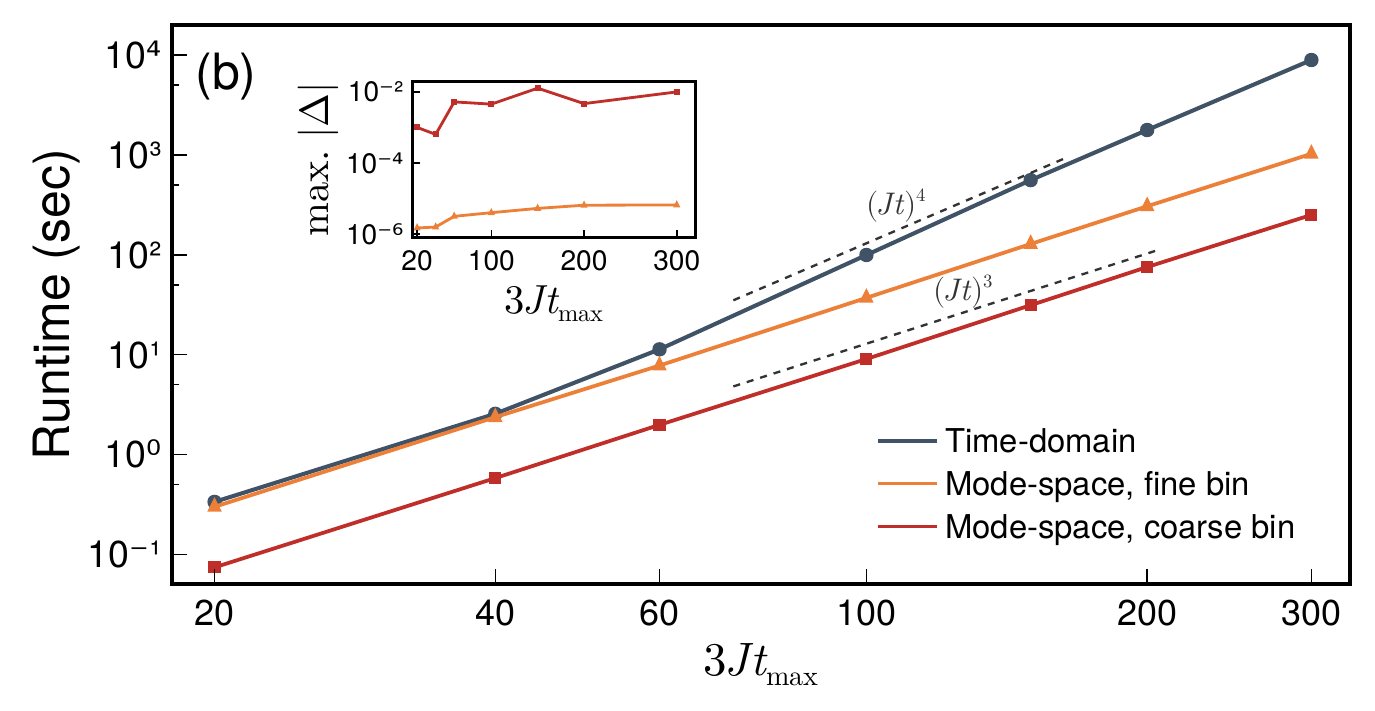}
	\caption{
		Long-time dynamics and time scaling of the mode-space recursion.
		(a) Real-time spin correlation in the Kitaev model with a three-spin
		interaction, computed up to \(3Jt_{\max}\sim1000\). Solid lines denote the
		mode-space recursion result, blue markers denote the shorter-time
		time-domain recursion result, and black markers denote direct determinant
		checks at selected times. The inset shows the absolute deviation of the
		mode-space result from the direct checks.
		(b) Runtime as a function of \(3Jt_{\max}\) at fixed \(L=30\), comparing the
		time-domain and mode-space recursions. Gray dash-dotted lines indicate
		reference cubic and quartic scalings. The inset shows the maximum absolute
		difference between the mode-space and time-domain recursion results for two
		energy-bin resolutions, \(n_b=3Jt_{\max}\) and \(n_b=12Jt_{\max}\).
	}
\end{figure}

We next demonstrate the advantage of the mode-space formulation, which enables access to substantially longer time scales. Figure~2(a) extends the computation to \(3Jt_{\max}\sim1000\), far beyond the range accessible with the time-domain recursion alone. We further validate the long-time results by comparing selected time points with direct determinant checks. Their agreement shows that the mode-space formulation captures the persistent oscillations with controlled accuracy, rather than producing them as numerical artifacts. Together with the time-domain benchmark in Fig.~1(a), this comparison shows that the mode-space formulation faithfully extends the same Levinson recursion, reproducing the exact short-time normalization while remaining stable at long times.

In Fig.~2(b), we fix \(L=30\) and vary the maximum dimensionless time \(3Jt_{\max}\). The time-domain recursion follows the effective
\(O((Jt_{\max})^4)\) growth, whereas the mode-space recursion exhibits scaling consistent with an effective \(O((Jt_{\max})^3)\) behavior over the
accessible range. This reduction arises because the Levinson reflection
matrices are evaluated directly in the spectral representation, without
reconstructing the full set of time-domain Toeplitz blocks. The inset shows that the deviations between the time-domain and mode-space
recursions remain small and decrease as the number of energy bins \(n_b\) is
increased. Thus, the mode-space formulation extends the
same principal-minor recursion beyond the practical reach of the time-domain
implementation.

\medskip
\noindent
\textit{Conclusion.\textbf{---}} We have identified a hidden principal-minor structure in Gaussian
local-quench dynamics: determinants at successive final times form the
leading principal minors of a single active block-Toeplitz matrix. This
structure converts the full time trace from a collection of independent
determinant problems into a single recursive object. It enables a time-domain block Levinson recursion and an exact mode-space reformulation whose binned implementation has systematically controllable accuracy. Benchmarks in the Kitaev model verify the accuracy of both formulations
against direct determinant calculations and demonstrate their ability
to access long-time Gaussian dynamics without an additional dynamical
truncation.

Beyond the Kitaev application, the essential ingredients are only a
finite active scattering sector and a time-translation-invariant
projected Green function. This separates the universal recursive
structure from the model-specific input, which enters through the local
scattering kernel and spectral data. The same construction
can therefore be incorporated into different analytical or numerical
schemes for X-ray-edge-type responses, Loschmidt echoes, local impurity
quenches, and related Gaussian determinant problems.


	\bibliography{./referencesss}

@article{anderson1967infrared,
	title   = {Infrared Catastrophe in {Fermi} Gases with Local Scattering Potentials},
	author  = {Anderson, Philip W.},
	journal = {Phys. Rev. Lett.},
	volume  = {18},
	pages   = {1049--1051},
	year    = {1967},
	doi     = {10.1103/PhysRevLett.18.1049}
}

@article{nozieres1969singularities,
	title   = {Singularities in the {X}-Ray Absorption and Emission of Metals. {III}. One-Body Theory Exact Solution},
	author  = {Nozi{\`e}res, P. and De Dominicis, C. T.},
	journal = {Phys. Rev.},
	volume  = {178},
	pages   = {1097--1107},
	year    = {1969},
	doi     = {10.1103/PhysRev.178.1097}
}

@article{schotte1969tomonaga,
	title   = {{Tomonaga}'s Model and the Threshold Singularity of {X}-Ray Spectra of Metals},
	author  = {Schotte, K. D. and Schotte, U.},
	journal = {Phys. Rev.},
	volume  = {182},
	pages   = {479--482},
	year    = {1969},
	doi     = {10.1103/PhysRev.182.479}
}

@article{knap2012time,
	title   = {Time-Dependent Impurity in Ultracold Fermions: Orthogonality Catastrophe and Beyond},
	author  = {Knap, Michael and Shashi, Aditya and Nishida, Yusuke and Imambekov, Adilet and Abanin, Dmitry A. and Demler, Eugene},
	journal = {Phys. Rev. X},
	volume  = {2},
	pages   = {041020},
	year    = {2012},
	doi     = {10.1103/PhysRevX.2.041020}
}

@article{silva2008statistics,
	title   = {Statistics of the Work Done on a Quantum Critical System by Quenching a Control Parameter},
	author  = {Silva, Alessandro},
	journal = {Phys. Rev. Lett.},
	volume  = {101},
	pages   = {120603},
	year    = {2008},
	doi     = {10.1103/PhysRevLett.101.120603}
}

@article{levitov1993charge,
	title   = {Charge Distribution in Quantum Shot Noise},
	author  = {Levitov, Leonid S. and Lesovik, Gordey B.},
	journal = {JETP Lett.},
	volume  = {58},
	pages   = {230--235},
	year    = {1993}
}

@article{klich2002full,
	title={Full Counting Statistics: An Elementary Derivation of {Levitov}'s Formula},
	author={Klich, Israel},
	journal={arXiv preprint cond-mat/0209642},
	year={2002},
	eprint={cond-mat/0209642},
	archivePrefix={arXiv}
}

@article{schonhammer2007full,
	title   = {Full Counting Statistics for Noninteracting Fermions: Exact Results and the {Levitov}--{Lesovik} Formula},
	author  = {Sch{\"o}nhammer, Kurt},
	journal = {Phys. Rev. B},
	volume  = {75},
	pages   = {205329},
	year    = {2007},
	doi     = {10.1103/PhysRevB.75.205329}
}

@article{gamayun2020fredholm,
	title   = {Fredholm Determinants, Full Counting Statistics and {Loschmidt} Echo for Domain Wall Profiles in One-Dimensional Free Fermionic Chains},
	author  = {Gamayun, Oleksandr and Lychkovskiy, Oleg and Caux, Jean-S{\'e}bastien},
	journal = {SciPost Phys.},
	volume  = {8},
	pages   = {036},
	year    = {2020},
	doi     = {10.21468/SciPostPhys.8.3.036}
}

@article{cetina2016ultrafast,
	title   = {Ultrafast Many-Body Interferometry of Impurities Coupled to a {Fermi} Sea},
	author  = {Cetina, Marko and Jag, Michael and Lous, Rianne S. and Fritsche, Isabella and Walraven, Jook T. M. and Grimm, Rudolf and Levinsen, Jesper and Parish, Meera M. and Schmidt, Richard and Knap, Michael and Demler, Eugene},
	journal = {Science},
	volume  = {354},
	pages   = {96--99},
	year    = {2016},
	doi     = {10.1126/science.aaf5134}
}

@article{gustavsson2006counting,
	title   = {Counting Statistics of Single Electron Transport in a Quantum Dot},
	author  = {Gustavsson, S. and Leturcq, R. and Simovi{\v{c}}, B. and Schleser, R. and Ihn, T. and Studerus, P. and Ensslin, K. and Driscoll, D. C. and Gossard, A. C.},
	journal = {Phys. Rev. Lett.},
	volume  = {96},
	pages   = {076605},
	year    = {2006},
	doi     = {10.1103/PhysRevLett.96.076605}
}

@article{banerjee2017neutron,
	title   = {Neutron Scattering in the Proximate Quantum Spin Liquid {$\alpha$}-{RuCl}$_3$},
	author  = {Banerjee, Arnab and Yan, Jiaqiang and Knolle, Johannes and Bridges, Craig A. and Stone, Matthew B. and Lumsden, Mark D. and Mandrus, David G. and Tennant, David A. and Moessner, Roderich and Nagler, Stephen E.},
	journal = {Science},
	volume  = {356},
	pages   = {1055--1059},
	year    = {2017},
	doi     = {10.1126/science.aah6015}
}

@article{kitaev2006anyons,
	title   = {Anyons in an Exactly Solved Model and Beyond},
	author  = {Kitaev, Alexei},
	journal = {Ann. Phys.},
	volume  = {321},
	pages   = {2--111},
	year    = {2006},
	doi     = {10.1016/j.aop.2005.10.005}
}

@article{baskaran2007exact,
	title   = {Exact Results for Spin Dynamics and Fractionalization in the {Kitaev} Model},
	author  = {Baskaran, G. and Mandal, Saptarshi and Shankar, R.},
	journal = {Phys. Rev. Lett.},
	volume  = {98},
	pages   = {247201},
	year    = {2007},
	doi     = {10.1103/PhysRevLett.98.247201}
}

@article{PhysRevLett.112.207203,
	title   = {Dynamics of a Two-Dimensional Quantum Spin Liquid: Signatures of Emergent {Majorana} Fermions and Fluxes},
	author  = {Knolle, J. and Kovrizhin, D. L. and Chalker, J. T. and Moessner, R.},
	journal = {Phys. Rev. Lett.},
	volume  = {112},
	pages   = {207203},
	year    = {2014},
	doi     = {10.1103/PhysRevLett.112.207203}
}

@article{knolle2015dynamics,
	title   = {Dynamics of Fractionalization in Quantum Spin Liquids},
	author  = {Knolle, Johannes and Kovrizhin, D. L. and Chalker, J. T. and Moessner, R.},
	journal = {Phys. Rev. B},
	volume  = {92},
	pages   = {115127},
	year    = {2015},
	doi     = {10.1103/PhysRevB.92.115127}
}

@article{udagawa2021theoretical,
	title   = {Theoretical Scheme for Finite-Temperature Dynamics of {Kitaev}'s Spin Liquids},
	author  = {Udagawa, Masafumi},
	journal = {J. Phys.: Condens. Matter},
	volume  = {33},
	pages   = {254001},
	year    = {2021},
	doi     = {10.1088/1361-648X/abf0bb}
}

@article{levinson1946wiener,
	title   = {The {Wiener} Root Mean Square Error Criterion in Filter Design and Prediction},
	author  = {Levinson, Norman},
	journal = {J. Math. Phys.},
	volume  = {25},
	pages   = {261--278},
	year    = {1946},
	doi     = {10.1002/sapm1946251261}
}

@article{trench1964algorithm,
	title   = {An Algorithm for the Inversion of Finite {Toeplitz} Matrices},
	author  = {Trench, William F.},
	journal = {J. Soc. Ind. Appl. Math.},
	volume  = {12},
	pages   = {515--522},
	year    = {1964},
	doi     = {10.1137/0112041}
}

@article{wiggins1965recursive,
	title   = {Recursive Solution to the Multichannel Filtering Problem},
	author  = {Wiggins, Ralph A. and Robinson, Enders A.},
	journal = {J. Geophys. Res.},
	volume  = {70},
	pages   = {1885--1891},
	year    = {1965},
	doi     = {10.1029/JZ070i008p01885}
}
	\clearpage
	\onecolumngrid
	\setcounter{equation}{0}
	\setcounter{figure}{0}
	\setcounter{table}{0}
	\setcounter{page}{1}
	
\end{document}